\documentclass[11pt,a4paper]{article}
\usepackage[T1]{fontenc}
\usepackage{lmodern,amsmath,amssymb,amsthm,microtype}
\usepackage[a4paper,top=26mm,bottom=26mm,left=27mm,right=27mm,includefoot,footskip=21pt]{geometry}
\usepackage{xurl}
\usepackage[hidelinks,bookmarksnumbered=true]{hyperref}
\usepackage{xcolor}
\usepackage{tikz}
\usepackage{float,booktabs}
\usetikzlibrary{arrows.meta}
\usepackage[font=small,labelfont=bf,labelsep=period,skip=7pt]{caption}
\definecolor{inkteal}{HTML}{075D63}
\definecolor{inkline}{HTML}{445766}
\definecolor{gridline}{HTML}{A6B3BA}
\definecolor{palegrid}{HTML}{E4F2F1}
\definecolor{bandfill}{HTML}{A1D2CF}
\definecolor{accent}{HTML}{8C3E0B}
\definecolor{accentfill}{HTML}{F9CD8D}
\newif\ifproofattachments
\IfFileExists{Converse.lean}{\proofattachmentstrue}{}
\ifproofattachments
  \usepackage{embedfile}
  \definecolor{prooflink}{HTML}{174E77}
  \ifdefined\pdfextension
    
  \else
    
  \fi
  \newsavebox{\proofbox}
  \AtBeginDocument{%
    \immediate\pdfobj stream attr{/Type/XObject/Subtype/Form/BBox[0 0 1 1]/Resources<<>>}{q Q}%
    \xdef\emptyappearance{\the\pdflastobj\space 0 R}%
    \embedfile[id=Converse.lean,mimetype=text/plain,desc={Proof of Deletion.subexponential}]{Converse.lean}%
    \embedfile[id=Review.lean,mimetype=text/plain,desc={Base-two bound and axiom checks}]{Review.lean}%
    \embedfile[id=lean-toolchain,mimetype=text/plain,desc={Lean version}]{lean-toolchain}%
    \embedfile[id=lakefile.toml,mimetype=text/plain,desc={Mathlib revision and build settings}]{lakefile.toml}%
    \embedfile[id=README.txt,mimetype=text/plain,desc={Proof guide and instructions}]{README.txt}%
    \embedfile[id=lean-check.txt,mimetype=text/plain,desc={Verification log}]{lean-check.txt}%
  }
  \newcommand{\proofsource}[1]{\leavevmode\begingroup
    \sbox{\proofbox}{\textcolor{prooflink}{\underline{\texttt{#1}}}}%
    \proofannot width \wd\proofbox height \dimexpr\ht\proofbox+1pt\relax
      depth \dimexpr\dp\proofbox+1pt\relax
      {/Subtype/FileAttachment /FS \embedfilegetobject{#1}{Filespec}
       /Contents(#1) /Name/Paperclip /F 0 /Border[0 0 0]
       /AP<< /N \emptyappearance >>}%
    \usebox{\proofbox}\endgroup}
\else
  \newcommand{\proofsource}[1]{\texttt{#1}}
\fi

\hypersetup{pdftitle={The zero-rate threshold for adversarial binary deletions},
 pdfauthor={Rikuya Hamai},
 pdfsubject={Worst-case deletions and unique decoding},
 pdfkeywords={binary deletion codes, longest common subsequence, zero-rate threshold}}
\newtheorem{theorem}{Theorem}
\newtheorem{lemma}{Lemma}[section]
\newcommand{\lcs}{\operatorname{LCS}}
\newcommand{\doi}[1]{\href{https://doi.org/#1}{\nolinkurl{#1}}}
\title{\LARGE The zero-rate threshold for adversarial binary deletions}
\author{Rikuya Hamai\\[.3em]
 {\small Department of Information Science and Technology, Kyushu University, Fukuoka, Japan}\\
 {\small\href{mailto:hamai.rikuya.226@s.kyushu-u.ac.jp}{\texttt{hamai.rikuya.226@s.kyushu-u.ac.jp}}\enspace
 \href{https://orcid.org/0009-0006-9575-3911}{ORCID 0009-0006-9575-3911}}}
\date{}
\makeatletter
\renewcommand{\@maketitle}{%
  \begingroup\centering
  {\LARGE\@title\par}\vskip 1em
  {\large\begin{tabular}[t]{c}\@author\end{tabular}\par}
  \endgroup}
\makeatother
\begin{document}
\maketitle
\begin{abstract}
We prove that any binary code of length \(n\) that corrects up to
\(\lfloor(\sqrt2-1)n\rfloor\) arbitrary deletions has at most \(2^{o(n)}\) codewords.
Together with the construction of Bukh, Guruswami and H{\aa}stad, this
shows that the zero-rate threshold for unique decoding is \(\sqrt2-1\).
The rate vanishes even at the threshold.
We assign a short record to each word. Two words with the same record
have a long common subsequence. In the main case, two bounded walks
read the words from opposite ends. On the grid of position pairs, we
use the walks to mark selected pairs of equal bits. Each mark has a
type and an integer level. Marks of the same type and level form a
common subsequence. Restricting the count to a diagonal band limits
the number of levels while retaining enough marks to obtain the bound.
\end{abstract}

\section{Introduction}\label{sec:goal}
Fix integers \(n\ge1\) and \(0\le d\le n\). An adversary deletes up to
\(d\) bits from a binary word of length \(n\). The receiver sees the
remaining bits in order, without their original positions. Following
Levenshtein~\cite[Sec.~1, pp.~845--846]{lev}, let \(M(n,d)\) be the largest
size of a code that allows unique recovery for every such deletion pattern.

Deleting zero or more bits gives a subsequence. Write \(\lcs(x,y)\) for the
length of a longest common subsequence of \(x\) and \(y\). The two words can
give the same output if and only if \(\lcs(x,y)\ge n-d\), since a longer
common subsequence can be shortened to length \(n-d\). Thus for \(0\le\delta\le1\) and \(d=\lfloor\delta n\rfloor\),
a code \(C\subseteq\{0,1\}^n\) corrects up to \(d\) deletions if and only if
\begin{equation}\label{sep}
 \lcs(x,y)<(1-\delta)n \qquad (x,y\in C,\ x\ne y),
\end{equation}
since \(n-d=\lceil(1-\delta)n\rceil\). The rate
\(R(\delta)=\limsup_{n\to\infty}n^{-1}\log_2 M(n,\lfloor\delta n\rfloor)\)
is positive precisely when, for some \(\beta>0\), at least \(2^{\beta n}\)
messages can be sent for arbitrarily large \(n\). The zero-rate
threshold is \(\sup\{\delta\in[0,1]:R(\delta)>0\}\).

Among any three binary words of length \(n\), two share a bit occurring
at least \(n/2\) times in each, so their LCS is at least \(n/2\). For any
fixed family size, the construction of Bukh and Zhou~\cite[Sec.~9, p.~18]{bz}
gives binary words such that every distinct pair has LCS at most \(n/2+o(n)\).
For sharp bounds, see Bukh and Ma~\cite[Theorem~1 and the bound following (1)]{bm}.
What is the largest constant \(\eta\) such that, for every \(\beta>0\)
and all sufficiently large \(n\) (depending on \(\beta\)), every set of
at least \(2^{\beta n}\) binary words of length \(n\) contains two
distinct words with LCS at least \((1/2+\eta)n\)?

Kash, Mitzenmacher, Thaler and Ullman~\cite[Section~1]{kmtu} asked which deletion fractions permit a positive rate.
Put \(t=\sqrt2-1\) and \(c=1-t=2-\sqrt2\).
Bukh, Guruswami and H{\aa}stad~\cite[Theorem~16]{bgh} explicitly
constructed positive-rate codes for every \(\delta<t\). Guruswami, He and Li~\cite[Theorem~1.1]{ghl}
proved that for some \(\delta<1/2\), the maximum code size is
at most quasipolynomial in \(n\). They suggested that \(t\) might be
the exact threshold~\cite[Section~9, question~1]{ghl}.

In a preprint, Mergen~\cite[Theorem~3, parts~1 and~2]{mergen} reports a
quasipolynomial upper bound on code size for each fixed
\(\delta>\delta_0\), where \(\delta_0=(165+4\sqrt5)/356<0.488608\).
Thus the zero-rate threshold is at most \(\delta_0\).
Our proof does not use this bound.

Our main result shows that the code size is subexponential even at \(\delta=t\).

\begin{theorem}\label{thm}
For every \(\sqrt2-1\le\delta\le1\), we have
\(\log_2 M(n,\lfloor\delta n\rfloor)=o(n)\) as \(n\to\infty\).
\end{theorem}

\noindent\textbf{Consequences of Theorem~\ref{thm}.}
Before giving the proof, we answer both questions above.
First, Theorem~\ref{thm} gives \(R(\delta)=0\)
for \(\delta\ge t\). For \(\delta<t\), apply~\cite[Theorem~14]{bgh} with
a binary alphabet and \(\varepsilon=(t-\delta)/2\). Since
\(2/(2+\sqrt2)+\varepsilon=c+\varepsilon<1-\delta\), the resulting codes
satisfy~\eqref{sep} and have rates bounded away from zero for infinitely
many block lengths. Hence the threshold is \(t\), with \(R(t)=0\).
This resolves the binary zero-rate threshold question in~\cite[Section~6]{bgh} and~\cite[Statement]{ait}.
The value of \(R(\delta)\) for \(\delta<t\) remains open in general.

Second, the answer to the LCS question is \(\eta=c-1/2=3/2-\sqrt2\).
For fixed \(\beta>0\) and all sufficiently large \(n\), Theorem~\ref{thm}
gives \(M(n,\lfloor tn\rfloor)<2^{\beta n}\). Any set of at least
\(2^{\beta n}\) binary words of length \(n\) must then violate~\eqref{sep}
at \(\delta=t\), so two distinct words have LCS at least \(cn\).
For any larger \(\eta\), take \(0<\varepsilon<1/2+\eta-c\)
in~\cite[Theorem~14]{bgh} to obtain a counterexample.

\smallskip
\noindent\textbf{Proof strategy for Theorem~\ref{thm}.}
We reduce Theorem~\ref{thm} to Lemma~\ref{lem} on fixed-length blocks.
Since \(M(n,d)\) is nonincreasing in \(d\), it suffices to treat \(\delta=t\).
By~\eqref{sep}, distinct codewords must then have LCS less than \(cn\).
We seek a short record for each word such that equal records guarantee
an LCS of at least \(cn\). Distinct codewords must then have distinct records, so the number of
records bounds the code size.

Following Guruswami, He and Li~\cite[Definition~8.1 and Lemmas~8.2, 8.4]{ghl},
we record local statistics for each block and call this record its color.
We need few colors to keep the record short and a long common subsequence
for each pair of blocks of the same color, so we can concatenate these
subsequences across blocks. The following lemma gives both properties.

\begin{lemma}[Coloring at a fixed block length]\label{lem}
For any \(\varepsilon,\rho>0\) there exist an integer \(L\ge1\) and a
coloring of \(\{0,1\}^L\) with at most \(2^{\rho L}\) colors such that
\begin{equation}\label{block}
           x,y\text{ of the same color}\quad\Longrightarrow\quad
           \lcs(x,y)\ge(c-\varepsilon)L .
\end{equation}
\end{lemma}

\begin{proof}[Proof of Theorem~\ref{thm} assuming Lemma~\ref{lem}]
Recording only the block colors would leave a loss of \(\varepsilon L\)
per block in~\eqref{block}. To reach \(cn\), we record a prefix verbatim
to offset this loss. For a related shortening argument, see
Mergen~\cite[proof of Corollary~1, pp.~36--37]{mergen}.

Fix \(0<\alpha<1/2\). Apply Lemma~\ref{lem} with \(\rho=\alpha\) and
\(\varepsilon=t\alpha/2\). The resulting block length \(L\) is independent
of \(n\). Record the first \(a=\lfloor\alpha n\rfloor\) bits of each word,
followed by the colors of the successive full blocks of length \(L\).
Discard any incomplete final block. If \(x\) and \(y\) have the same record,
concatenating the common prefix and the blockwise subsequences gives
\[
 \lcs(x,y)\ge a+(c-\varepsilon)(n-a-L)
       \ge cn+(t\alpha-\varepsilon)n-t-cL\ge cn
\]
for all sufficiently large \(n\). The second inequality uses
\(a\ge\alpha n-1\), and the last uses \(t\alpha-\varepsilon=t\alpha/2>0\).
By~\eqref{sep}, distinct codewords must have distinct records. There are at
most \(2^a 2^{\rho n}\le2^{2\alpha n}\) records. Letting \(\alpha\) tend to
zero proves the theorem.
\end{proof}

\noindent\textbf{Proof strategy for Lemma~\ref{lem}.}
It remains to prove Lemma~\ref{lem}. In Sections~\ref{sec:grid}--\ref{sec:finish}
we count matches that can be used together. Positions in the two words
index the columns and rows of a grid. A common subsequence uses at most
one match per column.

In~\cite[\href{https://github.com/gokhanmergen/agentic-information-theory/blob/c6fa80c842844a2ddaf9d1856e91535fc7165765/attempts/qary-adversarial-deletion-threshold/2026-12-12-codex-new-r1-e.md\#L79-L100}{``Matching from opposite ends''}]{aitq},
the first word leads the alignment from the left and the second from
the right. The method marks intervals at random in each word's sequence
of gap lengths (the numbers of zeros following successive ones).
See also Mergen~\cite[Sec.~VI.D, proof of Lemma~11]{mergen}.
In Section~\ref{sec:grid} two bounded walks read the words from opposite ends.
The resulting grid function \(F\) marks matches by type and level. Marks
of one type and level can be used together (Lemma~\ref{lem:order}).
Section~\ref{sec:count} bounds the density of marks and selects a depth
(Lemmas~\ref{lem:square} and~\ref{lem:depth}). In Section~\ref{sec:finish} a diagonal
band limits the number of levels in the main case of Lemma~\ref{lem:parent}.

\clearpage
\section{From bounded walks to ordered matches}\label{sec:grid}
We identify \(1,0\) with \(+1,-1\), respectively, and use half-open
intervals of positions. For a word \(f\) of length \(n\), index its signs
\(f_i\) by \(0\le i<n\) and the walk states by \(0\le i\le n\).
Fix an integer \(h\ge1\) and set \([x]_h=\min(h,\max(0,x))\).
Define the forward walk \(R\) and the backward walk~\(S\)~by
\[
 R_{i+1}=[R_i+f_i]_h,\qquad S_i=[S_{i+1}-f_i]_h .
\]
The initial states \(R_0,S_n\) are arbitrary integers in \([0,h]\).
The forward recursion is the load update for a carrier of capacity \(h\)
in the box--ball system with unit boxes~\cite{tm}. The backward recursion
applies the same update to the reversed, complemented word.

A step that leaves the state unchanged is a \emph{stall}. Let \(A_i,B_i\)
be the corresponding indicators at position \(i\) (one for a stall,
zero otherwise). The stall fraction on an interval is the average of
the relevant indicator. Thus
\[
 R_{i+1}-R_i=f_i(1-A_i),\qquad S_{i+1}-S_i=f_i(1-B_i).
\]

\subsection{Comparison of walks}

\begin{lemma}[Comparison of bounded walks]\label{lem:comparison}
For \(I=[l,r)\), \(0\le l\le r\le n\), and any real \(z_l,\ldots,z_r\in[0,h]\),
\begin{equation}\label{comp}
 \sum_{i\in I} A_i+|R_r-z_r|
 \le |R_l-z_l|+\sum_{i\in I}|f_i-(z_{i+1}-z_i)|.
\end{equation}
\end{lemma}

\begin{proof}
Since \(R_{i+1}\) lies between \(R_i+f_i\) and \(z_{i+1}\),
\(A_i+|R_{i+1}-z_{i+1}|=|R_i+f_i-z_{i+1}|\).
Apply the triangle inequality at \(z_i+f_i\) and sum over \(I\).
The terms \(|R_i-z_i|\) with \(l<i<r\) cancel.
\end{proof}

Taking \(z=S\) in Lemma~\ref{lem:comparison} makes the \(i\)-th summand on the right \(B_i\).
Reversing the word and negating the signs interchanges the walks.
Applying~\eqref{comp} in both directions therefore gives
\(\sum_{i\in I}(A_i-B_i)=|R_l-S_l|-|R_r-S_r|\). In particular,
\begin{equation}\label{reverse}
 \Big|\sum_{i\in I} A_i-\sum_{i\in I}B_i\Big|\le h .
\end{equation}

Write \(R_i(h),A_i(h)\) when the height varies. For an integer
\(h'>h\), take \(z_i=(h/h')R_i(h')\). The \(i\)-th summand in~\eqref{comp}
is \(1-h/h'+(h/h')A_i(h')\). Dropping the final distance and bounding
the initial one by \(h\) gives
\[
 \sum_{i\in I} A_i(h)\le h+(1-h/h')|I|+(h/h')\sum_{i\in I} A_i(h').
\]
Since \(h/h'<1\), we obtain
\begin{equation}\label{drop}
 \sum_{i\in I}\big(A_i(h)-A_i(h')\big)\le (1-h/h')|I|+h .
\end{equation}
If both forward walks start at zero, adding the same increment and
then clipping to the respective intervals preserves
\(0\le R_i(h')-R_i(h)\le h'-h\). A stall at either boundary
for \(h'\) then forces a stall at the corresponding boundary for \(h\). Thus \(A_i(h')\le A_i(h)\).

For the next estimate, assume \(h\ge2\) and partition \(I\) into
intervals \(U=[\ell_U,r_U)\) of length at most \(h/2\).
On each piece use \(z_i=h/2+\sum_{\ell_U\le s<i}f_s\) for \(\ell_U\le i\le r_U\).
Then \(z_i\in[0,h]\) and each summand vanishes. Resetting \(z_{r_U}\) to \(h/2\)
increases the final distance by at most \(\big|\sum_{i\in U} f_i\big|\).
Summing~\eqref{comp} with these resets gives
\begin{equation}\label{pieces}
                \sum_{i\in I} A_i\le h+\sum_U\Big|\sum_{i\in U} f_i\Big|.
\end{equation}

\clearpage
\begingroup
\setlength{\abovedisplayskip}{6pt plus 1pt minus 1pt}
\setlength{\belowdisplayskip}{6pt plus 1pt minus 1pt}
\setlength{\intextsep}{6pt plus 1pt minus 1pt}
\subsection{A function on the grid of positions}

Matches on a single diagonal \(i-j=\mathrm{const}\) form a common subsequence.
Skipping more bits in one word moves the next match to a different
diagonal. We adjust \(i-j\) so that matches on different diagonals can
share a value, keeping the function nondecreasing to the right and
nonincreasing upwards.

For words \(f,g\) of length \(n\), run \(R\) forward on \(f\) and \(S\) backward on \(g\).
Let \(A_i,B_j\) indicate stalls and \(P_i,Q_j\) count stalls before \(i,j\)
from the left. We want the correction to stay constant on a diagonal step across a match.
If \(f_i=g_j\), view the common bit as a word of length one. With left
state \(R_i\) and right state \(S_{j+1}\), the identity preceding~\eqref{reverse} gives
\[
 |R_{i+1}-S_{j+1}|-|R_i-S_j|=B_j-A_i .
\]
This cancels the change \(A_i-B_j\) in \(P_i-Q_j\). Thus for \(0\le i,j\le n\), set
\begin{equation}\label{grid}
 P_i=\sum_{0\le s<i} A_s,\qquad Q_j=\sum_{0\le s<j} B_s,\qquad
 F(i,j)=i-j+P_i-Q_j+|R_i-S_j|.
\end{equation}
A move of either walk changes the distance by \(\pm1\), while a stall
adds one to the corresponding count. Thus \(F\) changes by \(0\) or \(2\) to the
right and by \(0\) or \(-2\) upwards. Its parity is constant. Write \(F_0,F_x,F_y,F_{xy}\)
for its values at \((i,j),(i+1,j),(i,j+1),(i+1,j+1)\), respectively. Then
\begin{equation}\label{cell}
 f_i=g_j\ \Longrightarrow\ F_{xy}=F_0,\qquad
 f_i\ne g_j\ \Longrightarrow\ F_x-F_y=2+2A_iB_j .
\end{equation}
The first identity follows from the cancellation above.
For \(f_i=+1,\ g_j=-1\), the steps \(R_i\to R_{i+1}\) and \(S_{j+1}\to S_j\)
both move toward \(h\) or stall there. Their distance decreases by one
if exactly one stalls and is unchanged otherwise. Substitution gives
\eqref{cell}. Reflect the states about \(h/2\) for the other mismatch.

\subsection{Common subsequences at a fixed level}

The same value of \(F\) may persist along a row or column. A jump between
two given values, however, occurs at most once along it.
In a cell \((i,j)\) with \(f_i=g_j\), put an H mark if \(F_0-F_y=2\)
and a V mark if \(F_x-F_0=2\). Both marks may occur, each at level
\(\lfloor F_0/2\rfloor\). Leave cells with \(f_i\ne g_j\) unmarked.

In Figure~\ref{fig:marks} the level-\(1\) V marks are at
\((0,0),(2,1),(4,3),(5,5)\). The offsets \(i-j\) are \(0,1,1,0\),
yet \(F_0=2\) throughout and all four matches can be used in order.

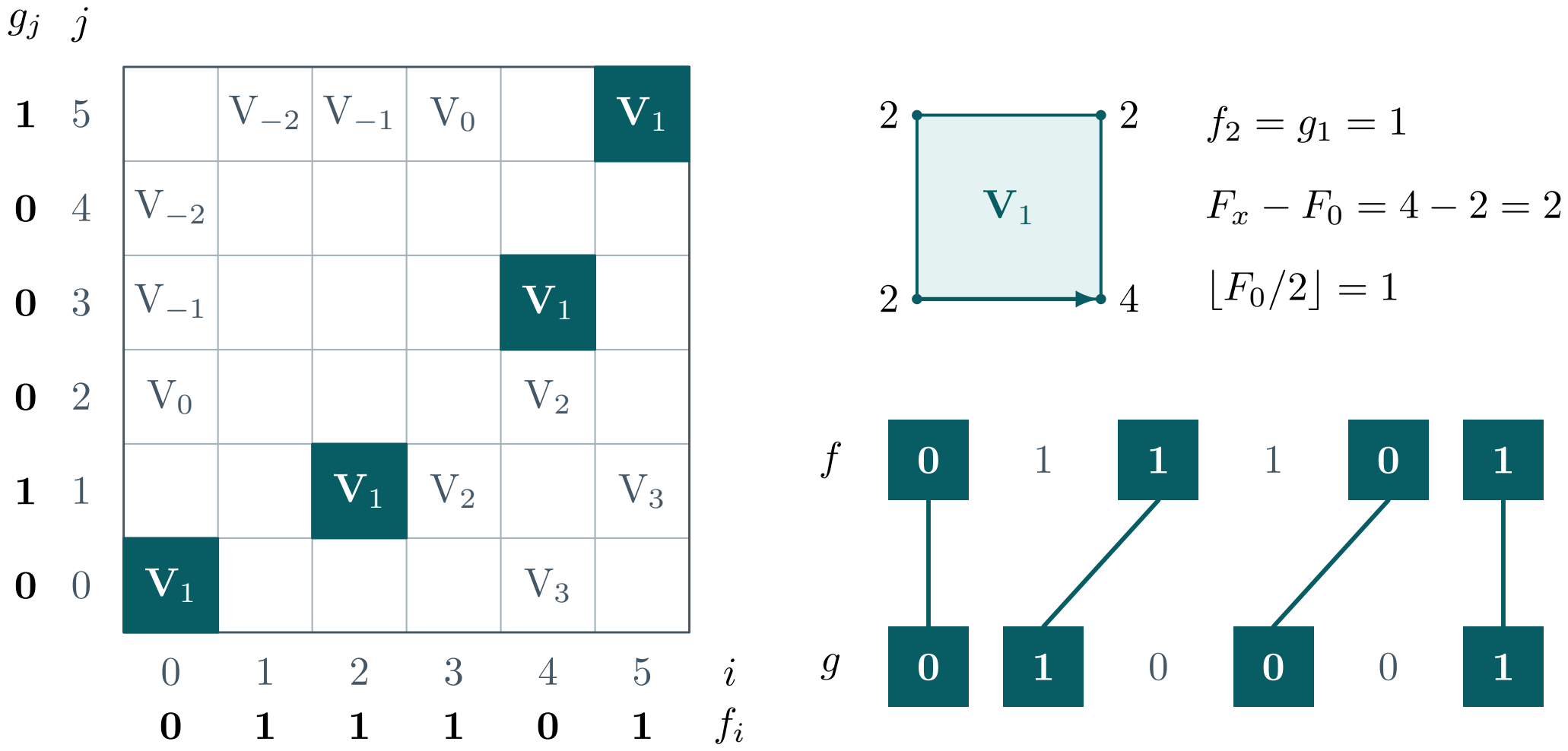
\begin{figure}[H]
\centering
% V marks computed from (7), with f=011101, g=010001, h=2, R_0=S_6=0.
% In increasing index order: R=0012212, S=2122100, P=0111222, Q=0001112.
% The grid uses the lower left corner as the origin.
\begin{tikzpicture}[x=1mm,y=1mm,font=\small,inner sep=0pt,
    line join=round,line cap=round]
  \begin{scope}[x=8.2mm,y=8.2mm]
    \draw[gridline,step=8.2mm,line width=.4pt] (0,0) grid (6,6);
    \draw[inkline,line width=.55pt] (0,0) rectangle (6,6);
    \foreach \i/\j/\ell in {0/2/0,0/3/-1,0/4/-2,1/5/-2,2/5/-1,3/5/0,
                              3/1/2,4/2/2,4/0/3,5/1/3}
      \node[text=inkline] at (\i+.5,\j+.5) {$\mathrm{V}_{\ell}$};
    \foreach \i/\j in {0/0,2/1,4/3,5/5}{
      \filldraw[fill=inkteal,draw=inkteal,line width=.55pt]
           (\i,\j) rectangle ++(1,1);
      \node[white] at (\i+.5,\j+.5) {$\mathbf{V}_1$};
    }
    \foreach \i/\a/\b in {0/0/0,1/1/1,2/1/0,3/1/0,4/0/0,5/1/1}{
      \node[inkline] at (\i+.5,-.42) {$\i$};
      \node[inkline] at (-.45,\i+.5) {$\i$};
      \node at (\i+.5,-.99) {$\mathbf{\a}$};
      \node at (-1.04,\i+.5) {$\mathbf{\b}$};
    }
    \node at (6.43,-.42) {$i$};
    \node at (-.45,6.45) {$j$};
    \node at (6.43,-.99) {$f_i$};
    \node at (-1.04,6.45) {$g_j$};
  \end{scope}
  % A single V mark: lower left, lower right, upper left, upper right.
  \begin{scope}[shift={(69,29)}]
    \draw[draw=inkteal,fill=palegrid,line width=.75pt] (0,0) rectangle (16,16);
    \draw[inkteal,-{Latex[length=2mm]},line width=1pt] (0,0)--(15.8,0);
    \node[inkteal] at (8,8) {$\mathbf{V}_1$};
    \foreach \x/\y/\val/\side in {0/0/2/east,16/0/4/west,0/16/2/east,16/16/2/west}{
      \fill[inkteal] (\x,\y) circle[radius=.45mm];
      \node[anchor=\side,inner xsep=1.5mm] at (\x,\y) {$\val$};
    }
    \node[anchor=west] at (25,15.2) {$f_2=g_1=1$};
    \node[anchor=west] at (25,8) {$F_x-F_0=4-2=2$};
    \node[anchor=west] at (25,.8) {$\lfloor F_0/2\rfloor=1$};
  \end{scope}
  % Join the corresponding positions, keeping the original order in both words.
  \begin{scope}[shift={(70,0)},x=10mm,y=1mm]
    \foreach \i/\j in {0/0,2/1,4/3,5/5}
      \draw[inkteal,line width=1.1pt] (\i,11.5)--(\j,.5);
    \node at (-.85,15) {$f$};
    \node at (-.85,-3) {$g$};
    \foreach \i in {1,3} \node[inkline] at (\i,15) {$1$};
    \foreach \j in {2,4} \node[inkline] at (\j,-3) {$0$};
    \foreach \i/\j/\b in {0/0/0,2/1/1,4/3/0,5/5/1}{
      \node[fill=inkteal,text=white,minimum size=7mm] at (\i,15) {$\mathbf{\b}$};
      \node[fill=inkteal,text=white,minimum size=7mm] at (\j,-3) {$\mathbf{\b}$};
    }
  \end{scope}
\end{tikzpicture}%
\caption{V marks for \(f=011101\) and \(g=010001\), with \(h=2\) and \(R_0=S_6=0\).
Subscripts give levels. The right panels show \(F\) at the corners of cell \((2,1)\) and the subsequence \(0101\) from the four level-\(1\) marks.}
\label{fig:marks}
\end{figure}
\endgroup
\clearpage

\begin{lemma}[Ordered matches]\label{lem:order}
The cells marked with a fixed type and level can be ordered so that
both coordinates increase strictly. Thus \(W\) marks on at most \(s_F\) levels
(\(s_F\ge1\)) yield a common subsequence of length at least \(W/(2s_F)\).
\end{lemma}

\begin{proof}
For marks at a fixed level, parity and~\eqref{cell} give \(F_0=F_{xy}=F_*\) for a single \(F_*\).
In each column \(F\) drops from \(F_*\) to \(F_*-2\) at most once.
For H marks at \((i,j),(i',j')\) with \(i'>i\), we have
\(F(i',j+1)\ge F_{xy}=F_*\), so the drop in column \(i'\) occurs above row \(j\).

For V marks, \(F\) rises from \(F_*\) to \(F_*+2\) at most once per row.
If \(j'>j\), then \(F(i+1,j')\le F_{xy}=F_*\), forcing \(i'>i\).
Thus each type and level gives a common subsequence (Figure~\ref{fig:marks}).
One of the at most \(2s_F\) groups contains at least \(W/(2s_F)\) marks.
\end{proof}

\section{Counting marks and choosing a partition depth}\label{sec:count}
We first bound the density of marks in a square. We then choose one
partition depth that works for all candidate walk heights.

\subsection{The number of marks in a square}

\begin{lemma}[Density of marks]\label{lem:square}
Choose an interval of length \(m\ge1\) in each of \(f\) and \(g\).
Let \(p,q\) be the mean signs on these intervals and \(a,b\) the respective
averages of \(A_i,B_j\). The number \(W\) of marks in the resulting square satisfies
\begin{equation}\label{square}
 \frac{W}{m^2}\ge \frac{1+a+b-ab}{2}+pq-\frac{2h}{m}.
\end{equation}
\end{lemma}

\begin{proof}
Let \(w_{ij}\) count the marks in cell \((i,j)\). Then
\[
 2w_{ij}=F_x-F_y-(1-f_i g_j)(1+A_i B_j).
\]
On a match, \(F_x-F_y=(F_x-F_0)+(F_0-F_y)\) is twice the number of marks.
On a mismatch, the last term cancels the difference by~\eqref{cell}.
Write \(G_{ij}=|R_i-S_j|\). By~\eqref{grid},
\[
 F_x-F_y=2+A_i+B_j+(G_{i+1,j}-G_{ij})-(G_{i,j+1}-G_{ij}).
\]
Each difference telescopes along one coordinate, leaving a sum of
absolute value at most \(mh\) over the square. Thus the mean of
\(F_x-F_y\) is at least \(2+a+b-2h/m\).

Let \(p_A,q_B\) be the means of \(f_iA_i,g_jB_j\) over the respective
intervals, including positions without stalls.
For independent uniform indices, the mean of
the subtracted term is \(1-pq+ab-p_Aq_B\). Summing the walk
increments gives \(|p-p_A|,|q-q_B|\le h/m\), hence \(|p_Aq_B-pq|\le2h/m\).
Substitute \(p_Aq_B\ge pq-2h/m\) into
\[
 \frac{2W}{m^2}\ge 2+a+b-\frac{2h}{m}-(1-pq+ab-p_Aq_B)
\]
and divide by two to obtain~\eqref{square}.
\end{proof}

If both stall fractions are near \(\theta\), the coordinates
\(i+P_i,j+Q_j\) advance by about \(1+\theta\) per step on average.
Dividing the first term of~\eqref{square} at \(a=b=\theta\) by this factor
suggests targeting \(\theta=t\), since \(t^2+2t=1\) gives
\[
 \frac{1+2\theta-\theta^2}{2(1+\theta)}
     =c-\frac{(\theta-t)^2}{2(1+\theta)}.
\]
The gain over \(1/2\) is \(\theta(1-\theta)/(2(1+\theta))\).
Mergen~\cite[proof of Proposition~5]{mergen} obtains the same function
as an upper bound on the fraction of a block saved in a single-ended alignment.
Section~\ref{sec:finish} justifies the choice of \(t\) by bounding
the number of levels in a diagonal band.

\clearpage
\subsection{Encoding forward stalls at multiple heights}

Given \(\varepsilon,\rho\) in Lemma~\ref{lem}, we first choose an integer
\(k\ge10\) to keep the loss in subsequence length within \(\varepsilon L\),
and put \(K=k^2\). We then hold \(k\) fixed and take an integer \(J\)
large enough to guarantee a suitable partition depth and at most
\(2^{\rho L}\) colors.

We summarize the parameters used below. We choose one depth \(\nu\) per
word. Each parent interval gets its own height \(h\) if a suitable
height exists.

\begin{center}
\small\renewcommand{\arraystretch}{1.22}
\begin{tabular*}{\linewidth}{@{\extracolsep{\fill}}lll@{}}
\toprule
Symbol & Value or range & Role \\
\midrule
\(k\) & \(k\ge10\) & Half-width of the band in child intervals\\
\(K\) & \(k^2\) & Number of children per parent\\
\(J\) & Chosen after \(k\) & Number of candidate depths\\
\(L,\ N\) & \(K^{2J},\ K^2L\) & Original and expanded word lengths\\
\(\nu\) & \(0\le\nu<J\) & Depth with \(K^\nu\) parents\\
\(T,\ m\) & \(N/K^\nu,\ T/K\) & Lengths of a parent and a child\\
\(h\) & Starting at \(K\) & Walk height used to tune the stall fraction\\
\bottomrule
\end{tabular*}
\end{center}

\noindent\textbf{Why repeat bits?}
For a forward walk starting at zero, the stall fraction is nonincreasing
in the height. We want it to
start above \(t\) at the first height \(K\). Replace each bit of a
length-\(L\) word with \(K^2\) consecutive copies to obtain a word of
length \(N\). A walk at height \(K\) can move at most \(K\) times while
reading a group of \(K^2\) identical bits. Its stall fraction on the
group is therefore at least \(1-1/K>t\).

Expanding both words multiplies their LCS by \(K^2\). Indeed, each
matched pair can be repeated \(K^2\) times. Conversely, in a common
subsequence of the expanded words, keep only the pairs numbered
\(1,1+K^2,1+2K^2,\ldots\). In each word the retained positions are
at least \(K^2\) apart, so they project to strictly increasing positions
in the original word.

\smallskip
\noindent\textbf{Choosing heights and encoding stalls.}
To avoid jumping over the target range near \(t\), we keep the term
\(1-h/h'\) in~\eqref{drop} small.
Starting with \(K\), list successive heights by replacing \(h\) with
\(h+\lfloor h/K\rfloor\) until the height first reaches or exceeds \(N\).
For consecutive heights \(h<h'\),
\[
 1+\frac{1}{2K}\le\frac{h'}{h}\le1+\frac{1}{K}.
\]
The upper bound gives \(1-h/h'\le1/K\). The lower bound limits the
list to \(O_K(\ln N)=O_K(J)\) entries, where the implicit constant
may depend on \(K\).

At each height, run the forward walk from
zero on the entire expanded word. Label each position with the sign
of its bit and the number of heights at which the walk stalls there.
By monotonicity, these heights form an initial segment of the list.
This nesting also follows from the numbered seats of the initially
empty carrier~\cite[Sec.~2.1, Eqs.~(2.1)--(2.2)]{msss}. The load at capacity \(h\) is
the number of occupied seats among the first \(h\), and at most one
seat changes at each step.
Thus the label determines the forward stall indicator at that position
for every height on the list. There are \(O_K(J)\) possible labels.
For example, \((+1,3)\) denotes a one with stalls precisely at the first
three heights. The distribution of labels on an interval therefore
determines its mean sign and its stall fraction at every listed height.

\smallskip
\noindent\textbf{Why record every height?}
In Section~\ref{sec:finish} we choose heights on parent intervals and use
\eqref{square} to count marks on pairs of children. The mean sign and
stall fraction on each parent should therefore approximate those on
its children. Since we choose heights after partitioning, we seek one
depth that works for all listed heights at once.

\clearpage
\subsection{Choosing a depth}

At each integer depth \(0\le \nu<J\), divide the word into \(K^\nu\) parent intervals of
length \(T=Km\). Divide each parent into \(K\) children of length
\(m=K^{2J+1-\nu}\). Call a parent \emph{good} if, for each of its children,
the mean sign and the forward stall fraction at every listed height
differ from the corresponding values for the parent by at most \(1/K\).
Call all other parents \emph{bad}.

Axenovich, Person and Puzynina~\cite[Theorem~6]{app} obtain a partition
regular in letter frequencies outside an arbitrarily small fraction of
a long word. We adapt the entropy
argument of Guruswami, He and Li~\cite[Lemmas~5.3--5.4]{ghl}, who label
each one by the largest dyadic scale satisfying a condition on the
intervening zeros, or zero if none exists~\cite[Definition~3.4]{ghl}.
Mergen~\cite[Sections~III.A and~III.C]{mergen} uses randomly shifted nested
partitions and labels each demand by the first level at which it receives
a token, or \(\infty\) if unmatched. Our labels encode stalls at every position.

\begin{lemma}[Choice of depth]\label{lem:depth}
For fixed \(K\) and all sufficiently large \(J\), every expanded word
admits a depth \(0\le\nu<J\) at which at most a fraction \(1/K\) of the
parents are bad.
\end{lemma}

\begin{proof}
Splitting a bad parent lowers the entropy of the label distribution
on average. We quantify this drop and use the initial entropy to bound
the sum of the drops over all depths.

Let \(\mu\) and \(\mu_j\) be the label distributions in a parent and
its child \(j\), \(0\le j<K\). Their values \(\mu(\lambda)\) and \(\mu_j(\lambda)\)
are the relative frequencies of label \(\lambda\). Write \(\|\mu_j-\mu\|_1=\sum_\lambda|\mu_j(\lambda)-\mu(\lambda)|\).
The entropy \(H(\mu)=-\sum_\lambda\mu(\lambda)\ln\mu(\lambda)\) satisfies
\[
 H(\mu)-\frac1K\sum_j H(\mu_j)
 =\frac1K\sum_{j,\lambda}\mu_j(\lambda)\ln\frac{\mu_j(\lambda)}{\mu(\lambda)}
 \ \ge\ \frac1{4K}\sum_j\|\mu_j-\mu\|_1^2 .
\]
The equality uses \(\mu=K^{-1}\sum_j\mu_j\), with zero weights omitted
in logarithmic sums. For \(\mu_j(\lambda)>0\) apply \(-\ln x\ge1-x\) at
\(x=\sqrt{\mu(\lambda)/\mu_j(\lambda)}\). The inner sum over \(\lambda\) for child \(j\) is at least
\(2-2\sum_\lambda\sqrt{\mu_j(\lambda)\mu(\lambda)}=\sum_\lambda(\sqrt{\mu_j(\lambda)}-\sqrt{\mu(\lambda)})^2\).
Cauchy--Schwarz gives the claim since
\(\sum_\lambda(\sqrt{\mu_j(\lambda)}+\sqrt{\mu(\lambda)})^2\le4\).
Each mean is the expectation of a function of the label with values
in \([-1,1]\). Hence a bad parent has a child with \(\|\mu_j-\mu\|_1>1/K\). The entropy drop is
therefore at least \(1/(4K^3)\).
Let \(H_\nu\) be the average entropy of the \(K^\nu\) intervals at depth
\(\nu\), for \(0\le\nu\le J\), and let \(b_\nu\) be the fraction of bad
parents for \(\nu<J\). Averaging over parents gives
\(H_\nu-H_{\nu+1}\ge b_\nu/(4K^3)\). Thus
\[
 \frac{1}{J}\sum_{\nu=0}^{J-1}b_\nu
 \le \frac{4K^3}{J}(H_0-H_J)
 \le \frac{4K^3}{J}H_0 .
\]
The \(O_K(J)\) possible labels give \(H_0=O_K(\ln J)\) uniformly in the word.
For large enough \(J\) the average is at most \(1/K\), so some depth
satisfies \(b_\nu\le1/K\).
\end{proof}

\section{Comparing words of the same color}\label{sec:finish}

The records in Mergen~\cite[Sec.~IV.A]{mergen} and in
Section~3 of the note \texttt{codex-scheduled}~\cite{ait} specify a
partition depth, exceptional blocks and zero counts in fine cells.
Both works use a deficit condition to select a window width for each
surviving block. A similar choice appears in~\cite[``Binary blocks and regularity'']{aitq}.
Here we count ones in the expanded word and choose a walk height by
the stall condition~\eqref{target}.

\clearpage
\noindent\textbf{Defining the color.}
For the coloring in Lemma~\ref{lem}, record for each word the
least depth at which at most a fraction \(1/K\) of the parents are bad.
Such a depth exists by Lemma~\ref{lem:depth}.
For each parent \(I\), record whether it is good and the number of ones
in each of its \(K^3\) equal pieces of length \(m/K^2\). Also record
the first height \(h\) on the list satisfying
\begin{equation}\label{target}
 h\le m/K,\qquad |\alpha_I(h)-t|\le2/K,\qquad
 \alpha_I(h)=T^{-1}\sum_{i\in I}A_i(h),
\end{equation}
or \(\bot\) if none exists. We require \(h\le m/K\) to keep the error \(2h/m\) in~\eqref{square} at most \(2/K\).

The resulting record is the color.
There are at most \(K^J=\sqrt L\) parents. Each parent contributes
\(K^3\) counts of at most \(N\), a flag indicating whether it is good and a height or \(\bot\). The list has \(O_K(J)\) entries. This takes \(O_K(J)\) bits per parent. Thus the number
of colors is at most \(2^{O_K(J\sqrt L)}=2^{o(L)}\) for fixed \(k\) as \(J\to\infty\).

Let \(x,y\) be words of the same color and \(f,g\) their respective
expansions. Their partitions and sets of good parents coincide.

\begin{lemma}[Comparison of good parent intervals]\label{lem:parent}
For every common good parent interval \(I\) of length \(T\), the restrictions
of \(f\) and \(g\) to \(I\) satisfy
\[
 \lcs(f|_I,g|_I)\ge\gamma_k T,\qquad
 \gamma_k=\frac{(k-2)(2t-8/K)}{(1+t)k+15}.
\]
\end{lemma}

\begin{proof}
Fix \(I\). The common color gives either the same height or \(\bot\) for
both words. A common height lets us count marks with both stall fractions
near \(t\). With \(\bot\), the stall fraction stays high even at the largest
candidate at most \(m/K\). By~\eqref{pieces} the absolute imbalances
in the pieces then have a large sum. We treat this case first.

\subsection{Blocks with no recorded height}

Suppose both records give \(\bot\). The first height \(K\) is at most \(m/K\)
since \(\nu<J\) gives \(m\ge K^2\). Parent boundaries lie between groups of
copies as \(K^2\) divides \(T\). Thus \(\alpha_I(K)\ge1-1/K>t\).
For consecutive heights \(h<h'\le m/K\), \eqref{drop} gives
\[
 \alpha_I(h)-\alpha_I(h')\le 1-h/h'+h/T\le 1/K+1/K^2\le 2/K .
\]
Let \(h_*\) be the largest listed height at most \(m/K\). Then
\(\alpha_I(h_*)\ge t\), since otherwise the first height at which the
fraction falls below \(t\) would satisfy~\eqref{target}.
Since \(m/K<N\), the list continues past \(h_*\). Consecutive heights have ratio at most two, so \(h_*\ge m/(2K)\).

Each piece \(U\) has length \(m/K^2\le h_*/2\), so~\eqref{pieces} gives
\[
 \sum_U\Big|\sum_{i\in U} f_i\Big|\ge T\alpha_I(h_*)-h_*\ge tT-h_* .
\]
The inner sum counts ones minus zeros in \(U\). The color fixes both
counts in each piece.
As in~\cite[Lemmas~3.6 and~8.3]{ghl} and~\cite[proof of Lemma~3(1)]{mergen},
we match the majority bit in each piece. In a tie, we choose the same bit in both words.
This gives half the length plus half the absolute imbalance. Concatenating gives length
\[
 \frac12\left(T+\sum_U\Big|\sum_{i\in U} f_i\Big|\right)
 \ge \frac{(1+t)T-h_*}{2}\ge cT ,
\]
where \(h_*/T\le 1/K^2\) and \(K\ge100\). This suffices since
\(\gamma_k\le 2t/(1+t)=c\).

\clearpage
\setlength{\abovedisplayskip}{7pt plus 2pt minus 2pt}
\setlength{\belowdisplayskip}{7pt plus 2pt minus 2pt}
\setlength{\belowdisplayshortskip}{4pt plus 2pt minus 2pt}
\setlength{\intextsep}{10pt plus 2pt minus 2pt}
\subsection{Blocks with a common height}

Suppose the two parents have the same recorded height \(h\).
On the first parent, retain the forward walk at height \(h\), including
its state at the left endpoint. On the second, start the backward walk
in state zero at the right endpoint. Index each parent from its left
endpoint and set \(P_0=Q_0=0\). We define a single function \(F\) on the
entire parent square, without restarting the walks or resetting the
counts at child boundaries.

Choose a child in each parent. Their Cartesian product is a \emph{child square}. By~\eqref{target}, each parent's
forward stall fraction is within \(2/K\) of \(t\). Since both parents
are good, the corresponding fractions for the chosen children are
within \(3/K\) of \(t\). For the child chosen from the second parent,
switching to the backward walk changes this fraction by at most
\(h/m\le1/K\) by~\eqref{reverse}. Thus, in the notation of Lemma~\ref{lem:square},
\[
 |a-t|\le 3/K,\qquad |b-t|\le 4/K .
\]
The recorded bit counts give the two parents the same mean sign \(\sigma\).
Since both parents are good, \(|p-\sigma|,|q-\sigma|\le1/K\). As \(|p|,|\sigma|\le1\),
\[
 pq=\sigma^2+p(q-\sigma)+\sigma(p-\sigma)\ge -2/K .
\]

Write \(D(a,b)=(1+a+b-ab)/2\). The identity \(t^2+2t=1\) gives
\(D(t,t)=2t\), and both partial derivatives of \(D\) have absolute
value at most \(1/2\) on \([0,1]^2\). Hence
\[
 D(a,b)\ge 2t-\frac{|a-t|+|b-t|}{2}\ge 2t-\frac{7}{2K}.
\]
Substituting these bounds and \(h/m\le1/K\) into~\eqref{square}
now gives, in every child square,
\begin{equation}\label{density}
 \frac{W}{m^2}\ge 2t-\frac{7}{2K}-\frac{2}{K}-\frac{2}{K}
 =2t-\frac{15}{2K}\ge 2t-\frac{8}{K}.
\end{equation}

\subsection{Counting levels in a diagonal band}

Index the children from zero. Retain the pairs \((u,v)\) satisfying
\[
 k\le u<K-k,\qquad u-k\le v<u+k .
\]
Each of the \(K-2k\) choices of \(u\) allows \(2k\) choices of \(v\).
In any retained square, \(|u-v|\le k\) and the offsets within the two
children differ by less than \(m\). Thus \(|i-j|\le(k+1)m\).

This restriction to a diagonal band (Figure~\ref{fig:band}) will bound the range of \(F\).

\begin{figure}[H]
\centering
% Left: 100 x 100 child squares. Right: u=40,...,60; v=38,...,61.
% Both views use exactly 10 <= u < 90 and u-10 <= v < u+10.
\begin{tikzpicture}[x=1mm,y=1mm,font=\small,inner sep=0pt,
    line join=round,line cap=round]
  \begin{scope}[x=.51mm,y=.51mm]
    \fill[gray!8] (0,0) rectangle (10,100) (90,0) rectangle (100,100);
    \def\bandpath{(10,0)
      \foreach \u in {10,...,89}{-- (\u,\u-10) -- (\u+1,\u-10)}
      \foreach \u in {89,...,10}{-- (\u+1,\u+10) -- (\u,\u+10)}
      -- cycle}
    \fill[bandfill] \bandpath;
    \draw[gridline,line width=.25pt,step=5.1mm] (0,0) grid (100,100);
    \draw[inkteal,line width=.42pt] \bandpath;
    \draw[inkline,line width=.55pt] (0,0) rectangle (100,100);
    \draw[inkline,dash pattern=on 2pt off 2pt,line width=.55pt] (0,0)--(100,100);
    \filldraw[fill=accent,draw=accent,line width=.55pt] (50,40) rectangle (51,60);
    \draw[black,line width=.7pt] (40,38) rectangle (61,62);
    \coordinate (detailtop) at (61,62);
    \coordinate (detailbottom) at (61,38);
    \foreach \u in {0,50,99}{
      \node[below=1.4mm] at (\u+.5,0) {$\u$};
      \node[left=1.4mm] at (0,\u+.5) {$\u$};
    }
    \node[right=1.7mm] at (100,0) {$u$};
    \node[above=1.7mm] at (0,100) {$v$};
    \draw[inkline,line width=.6pt] (10,103)--(10,107)--(90,107)--(90,103);
    \node[fill=white,inner xsep=1.5mm] at (50,107) {$K-2k=80$};
  \end{scope}
  \begin{scope}[shift={(74,0)},x=2.125mm,y=2.125mm]
    \draw[inkline,line width=.45pt,dash pattern=on 2pt off 2pt]
       (detailtop)--(0,24) (detailbottom)--(0,0);
    \begin{scope}
      \clip (0,0) rectangle (21,24);
      % The detail starts at (40,38), so the lower bound becomes v'=u'-8.
      \def\detailpath{(0,-8)
        \foreach \u in {0,...,20}{-- (\u,\u-8) -- (\u+1,\u-8)}
        \foreach \u in {20,...,0}{-- (\u+1,\u+12) -- (\u,\u+12)}
        -- cycle}
      \fill[bandfill] \detailpath;
      \fill[accentfill] (10,2) rectangle (11,22);
      \draw[white,step=2.125mm,line width=.43pt] (0,0) grid (21,24);
      \draw[inkline!42,step=2.125mm,line width=.22pt] (0,0) grid (21,24);
      \draw[inkteal,line width=.62pt] \detailpath;
      \draw[accent,line width=1pt] (10,2) rectangle (11,22);
    \end{scope}
    \draw[inkline,line width=.55pt] (0,0) rectangle (21,24);
    \foreach \u/\x in {40/0,50/10,60/20}
      \node[below=1.4mm] at (\x+.5,0) {$\u$};
    \foreach \v/\y in {40/2,50/12,59/21}
      \node[left=1.5mm,fill=white,inner sep=.45mm] at (0,\y+.5) {$\v$};
    \node[right=1.7mm] at (21,0) {$u$};
    \node[above=1.7mm] at (0,24) {$v$};
    \draw[accent,line width=.5pt,densely dashed] (11,2)--(22,2) (11,22)--(22,22);
    \draw[accent,line width=.75pt] (22,2)--(23,2)--(23,22)--(22,22);
    \node[rotate=90,accent,fill=white,inner xsep=1.6mm] at (23,12) {$2k=20$};
  \end{scope}
\end{tikzpicture}%
\caption{The diagonal band for \(k=10\) and \(K=100\). The left grid shows every tenth
child boundary. Each of the \(80\) retained columns contains \(20\) child squares.
On the right, each square represents \(m^2\) pairs of positions. In column \(u=50\)
we keep rows \(40\) through \(59\).}
\label{fig:band}
\end{figure}
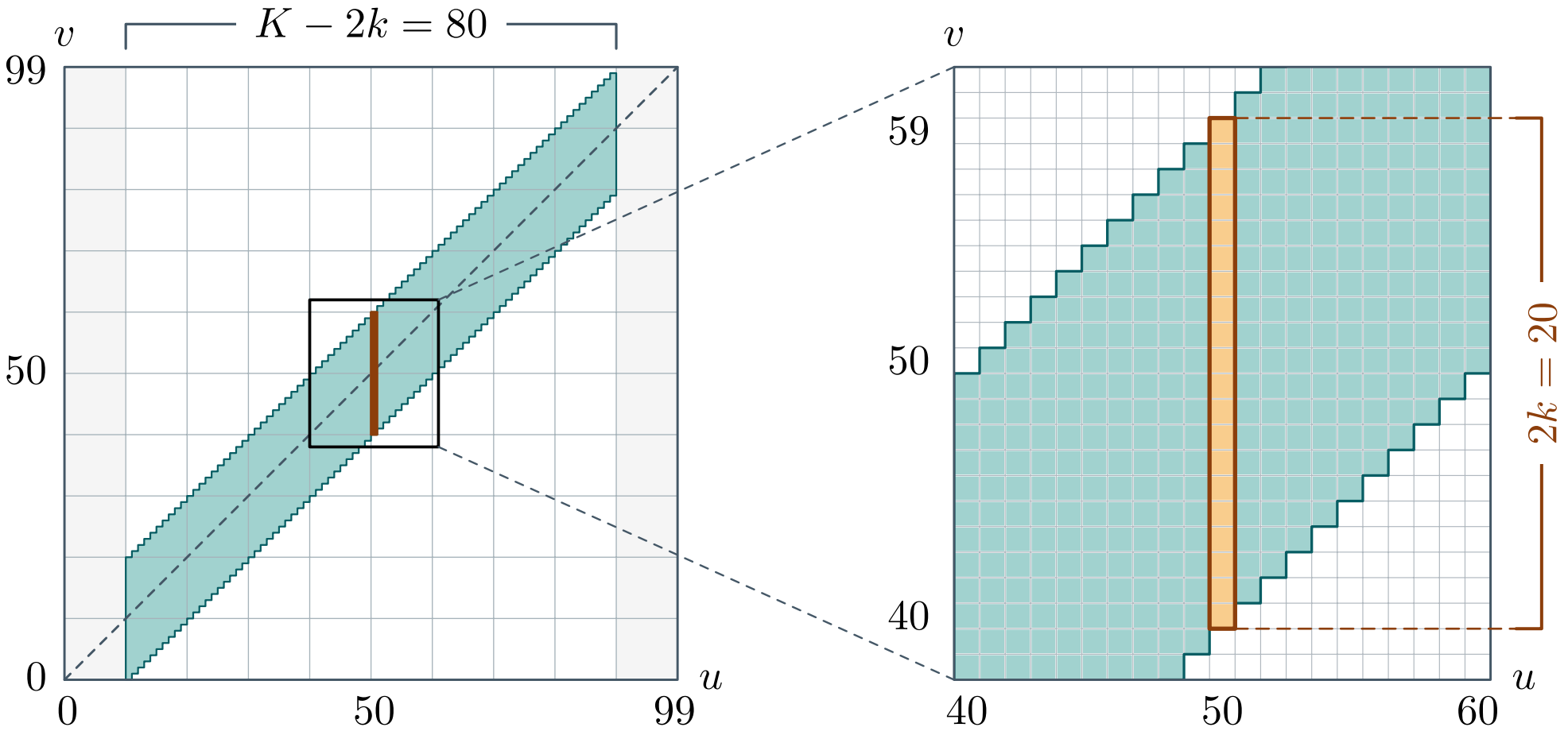
\clearpage

The choice of band width balances two losses. As we show next, the
stall count on a prefix differs from \(t\) times its length by \(O(m)\).
We want this error to be small compared with the half-width \(km\),
while discarding only a small fraction \(2k/K\) of the columns at the
two ends. Taking \(K=k^2\) makes both the relative error and the discarded
fraction \(O(1/k)\).

For a prefix of length \(i=\ell m+\xi\), where \(0\le \xi<m\), each full
child contributes an error of at most \(4m/K\) to the stall count.
On the remainder, both the count and \(t\xi\) lie in \([0,\xi]\). Since
\(\ell\le K\), we have
\[
 |P_i-ti|\le \ell\,\frac{4m}{K}+\xi\le 5m,\qquad |Q_j-tj|\le 5m ,
\]
where the second estimate follows in the same way. By~\eqref{grid}
and \(|R_i-S_j|\le h\),
\[
 |F(i,j)|\le (1+t)(k+1)m+10m+h\le ((1+t)k+13)m=:D_0 .
\]
Here \(1+t<2\) and \(h\le m\). The number of distinct levels
\(\lfloor F/2\rfloor\) in the band is at most
\[
 \lfloor D_0/2\rfloor-\lfloor-D_0/2\rfloor+1
 \le D_0+2\le ((1+t)k+15)m .
\]

Since we use a single function \(F\) throughout the band,
Lemma~\ref{lem:order} applies to the union of the retained squares.
Multiplying~\eqref{density} by \(m^2\) and summing over the disjoint squares
gives a lower bound on the total number of marks. We divide by twice
the upper bound on the number of levels and then by \(T=Km\).
Using \(K=k^2\), we obtain
\begin{equation}\label{final}
 \frac{\lcs(f|_I,g|_I)}{T}\ge
 \frac{(K-2k)2k(2t-8/K)m^2}{2((1+t)k+15)mT}
 =\gamma_k .\qedhere
\end{equation}
\end{proof}

\begin{proof}[Proof of Lemma~\ref{lem}]
By Lemma~\ref{lem:depth} and the choice of depth, good parents cover at
least a fraction \(1-1/K\) of each word. Concatenate the subsequences
from Lemma~\ref{lem:parent} in order, skipping the bad parents. Undoing
the repetitions preserves the LCS fraction, so
\[
 \frac{\lcs(x,y)}{L}\ge (1-1/K)\gamma_k
 \ \xrightarrow[k\to\infty]{}\ \frac{2t}{1+t}=c .
\]
First choose \(k\) large enough that \((1-1/K)\gamma_k\ge c-\varepsilon\). With this \(k\) fixed, choose \(J\) large enough for
the depth argument and for the number of colors to be at most
\(2^{\rho L}\). This proves~\eqref{block}.
\end{proof}

\paragraph{Formal verification.}
Fix \(t\le\delta\le1\) and \(\tau>0\).
The theorem \texttt{Deletion.subexponential} in \proofsource{Converse.lean}
gives \(|C|<\exp(\tau n)\) for all sufficiently large \(n\) and every
binary code \(C\) of length \(n\) correcting up to \(\lfloor\delta n\rfloor\)
deletions. In \proofsource{Review.lean}, the corollary
\texttt{PreprintReview.binary\_rate\_bound} takes \(\tau=\varepsilon\ln 2\)
to obtain \(|C|<2^{\varepsilon n}\) for each fixed \(\varepsilon>0\).
Taking the maximum over \(C\) gives the same bound for
\(M(n,\lfloor\delta n\rfloor)\), which is equivalent to Theorem~\ref{thm}
as \(\varepsilon>0\) is arbitrary. The formalization covers the upper bound only.

The ancillary files \proofsource{lean-toolchain} and \proofsource{lakefile.toml}
specify Lean 4.28.0 and Mathlib v4.28.0 (commit \texttt{8f9d9cff6bd7}).
For both theorems, \texttt{\#print axioms} reports only \texttt{propext},
\texttt{Classical.choice} and \texttt{Quot.sound}.
See \proofsource{README.txt} for instructions and \proofsource{lean-check.txt} for the log.

\section*{Acknowledgments}
This work was supported by JST BOOST, Japan Grant Number \mbox{JPMJBS2406}.

OpenAI's ChatGPT generated the proof of the upper bound, wrote the
accompanying Lean files, ran the verification checks, and drafted the
abstract and Sections~1--4. Anthropic's Claude provided feedback on
an earlier draft.

\end{document}